\documentclass[trackchanges]{aastex701}

\usepackage{amsmath}

\begin{document}

\title{Photocentric Orbits and Companion Mass Constraints\\ for Galactic Wolf--Rayet Stars from Gaia DR4 Epoch Astrometry}

\author{Dejian Liu}
\affiliation{College of Mathematics and Physics, China Three Gorges University, Yichang 443000, People's Republic of China}
\affiliation{Center for Astronomy and Space Sciences, China Three Gorges University, Yichang 443000, People's Republic of China}
\email{}

\author{Kangteng Chang}
\affiliation{College of Mathematics and Physics, China Three Gorges University, Yichang 443000, People's Republic of China}
\affiliation{Center for Astronomy and Space Sciences, China Three Gorges University, Yichang 443000, People's Republic of China}
\email{}

\author{Yao Huang}
\affiliation{College of Mathematics and Physics, China Three Gorges University, Yichang 443000, People's Republic of China}
\affiliation{Center for Astronomy and Space Sciences, China Three Gorges University, Yichang 443000, People's Republic of China}
\email{}

\author{YingJie Li}
\affiliation{Purple Mountain Observatory, Chinese Academy of Sciences, Nanjing 210023, People's Republic of China}
\affiliation{State Key Laboratory of Radio Astronomy and Technology, Purple Mountain Observatory, Chinese Academy of Sciences, 10 Yuanhua Road, Nanjing 210023, China}
\affiliation{School of Astronomy and Space Science, University of Science and Technology of China, Hefei 230026, People's Republic of China}
\email{}

\author{Zehao Lin}
\affiliation{Purple Mountain Observatory, Chinese Academy of Sciences, Nanjing 210023, People's Republic of China}
\email{}

\author{Xianjin Shen}
\affiliation{Purple Mountain Observatory, Chinese Academy of Sciences, Nanjing 210023, People's Republic of China}
\affiliation{School of Astronomy and Space Science, University of Science and Technology of China, Hefei 230026, People's Republic of China}
\email{}

\author{Jingjing Li}
\affiliation{Purple Mountain Observatory, Chinese Academy of Sciences, Nanjing 210023, People's Republic of China}
\affiliation{State Key Laboratory of Radio Astronomy and Technology, Purple Mountain Observatory, Chinese Academy of Sciences, 10 Yuanhua Road, Nanjing 210023, China}
\affiliation{School of Astronomy and Space Science, University of Science and Technology of China, Hefei 230026, People's Republic of China}
\email{}

\author{Ye Xu}
\affiliation{Purple Mountain Observatory, Chinese Academy of Sciences, Nanjing 210023, People's Republic of China}
\affiliation{State Key Laboratory of Radio Astronomy and Technology, Purple Mountain Observatory, Chinese Academy of Sciences, 10 Yuanhua Road, Nanjing 210023, China}
\affiliation{School of Astronomy and Space Science, University of Science and Technology of China, Hefei 230026, People's Republic of China}
\affiliation{Xinjiang Astronomical Observatory, Chinese Academy of Sciences, Urumqi, Xinjiang, 830011, People's Republic of China}
\email{}

\author{Gang Wu}
\affiliation{Xinjiang Astronomical Observatory, Chinese Academy of Sciences, Urumqi, Xinjiang, 830011, People's Republic of China}
\email[show]{wug@xao.ac.cn}

\author{YuXin He}
\affiliation{Xinjiang Astronomical Observatory, Chinese Academy of Sciences, Urumqi, Xinjiang, 830011, People's Republic of China}
\email{}

\author{Jarken Esimbek}
\affiliation{Xinjiang Astronomical Observatory, Chinese Academy of Sciences, Urumqi, Xinjiang, 830011, People's Republic of China}
\email{}

\correspondingauthor{Gang Wu}
\begin{abstract}
Wolf--Rayet (WR) binaries provide important constraints on the late stages of massive binary evolution and the formation of compact objects. Using \textit{Gaia} Data Release 4 epoch astrometry, we searched 228 Galactic WR stars for photocentric orbits with periods of 10--10\,000 days. The search yielded 12 candidate orbits with best-fit periods ranging from 30.83 to 2583.49 days and a median of 721.47 days. For WR~98 and WR~140, we present the first orbital fits combining \textit{Gaia} DR4 epoch astrometry with published radial velocities of both components. The joint fit for WR~140 yields dynamical masses of $13.71^{+1.81}_{-1.64}~{\rm M_\odot}$ for the WR star and $37.31^{+3.16}_{-2.67}~{\rm M_\odot}$ for the O star. For WR~98, the poorly constrained inclination limits the mass estimates to the projected values, $M_{\rm{WR}} \sin^3 i = 25.6^{+5.5}_{-4.5}~{\rm M_\odot}$ and $M_2\sin^3 i = 21.3^{+4.4}_{-3.5}~{\rm M_\odot}$. Under the assumption of negligible companion flux in the \textit{Gaia} $G$ band, the inferred companion masses are approximately $16.90^{+6.49}_{-6.47}~{\rm M_\odot}$, $18.54 \pm 6.15~{\rm M_\odot}$, and $9.48 \pm 2.75~{\rm M_\odot}$ for WR~14, WR~105, and WR~142a, respectively.

\end{abstract}



\section{Introduction}
\label{sec:introduction}

Wolf--Rayet (WR) stars are hot, luminous, massive stars with powerful winds. Classical WR stars have lost most or all of their hydrogen-rich envelopes, exposing the products of hydrogen or helium burning at their surfaces. These surface abundances make WR stars valuable probes of mass loss and the late stages of massive star evolution \citep{Crowther+2007}. Stellar winds and mass transfer in binaries can both strip the hydrogen-rich envelope, but they affect the mass ratio and orbital separation differently \citep{Marchant+2024}. Measurements of the component masses and orbital periods of WR binaries can help reconstruct their interaction histories and constrain the relative contributions of these two stripping mechanisms to WR star formation. WR binaries with neutron star or black hole companions may also evolve into double compact object systems \citep{Korb+2025}.

Spectroscopic surveys of Galactic WR stars in the northern sky suggest that nitrogen-sequence (WN) binaries tend to have shorter orbital periods than carbon-sequence (WC) binaries \citep{Dsilva+2020,Dsilva+2022,Dsilva+2023}. Whether this difference extends to the Galactic WR binary population as a whole remains unclear \citep{Deshmukh+2024}. Among Galactic WR binaries with measured orbits, the fraction with periods of roughly 200--2000 days is smaller than some binary evolution models predict \citep{Briel+2026}. Radial velocity (RV) semiamplitudes tend to be small in long-period or low-inclination systems, and adequate phase coverage of long-period systems often requires years of monitoring. Strong WR winds and excess emission from the wind collision zone can also distort emission-line profiles and bias RV measurements \citep{Dsilva+2022,Grant+2022}.

For a double-lined spectroscopic binary (SB2), the two RV curves yield the projected masses $M_1\sin^3 i$ and $M_2\sin^3 i$, but determining the dynamical masses requires an independent constraint on the orbital inclination $i$ \citep{Halbwachs+2014}. Long-baseline interferometry can directly resolve both components of a binary and determine their relative orbit, thereby constraining the orbital inclination \citep{Monnier+2011,Thomas+2021,Holdsworth+2024}. For systems such as WR~133, WR~137, and WR~140, combining interferometric and spectroscopic observations with distances inferred from \textit{Gaia} parallaxes has yielded tighter constraints on the component masses \citep{Richardson+2021,Thomas+2021,Richardson+2024}. However, owing to limitations in angular resolution and sensitivity, as well as the brightness contrast between the components, complete interferometric orbits are available for only a few WR binaries \citep{Deshmukh+2024,Richardson+2025}.

For unresolved binaries, \textit{Gaia} can constrain the inclination by tracing the motion of the photocenter \citep{Chevalier+2023}. Previous searches for unresolved companions to WR stars have relied on goodness-of-fit statistics from \textit{Gaia} single-star astrometric solutions \citep{Zhang+2020,Markovic+2026}. Epoch astrometry from \textit{Gaia} Data Release 4 \citep[DR4,][]{GDR4+26} has yielded candidate photocentric orbits for a few systems \citep{GaiaMassive+2026,Janssens+2026}. However, systematic searches for Galactic WR binaries using epoch astrometry remain scarce. For WR stars with double-lined spectroscopic orbits, it remains unclear how precisely the photocenter motion measured by \textit{Gaia} can constrain the inclination and hence the component masses.

Using \textit{Gaia} DR4 epoch astrometry, we systematically search for periodic photocenter motion in Galactic WR stars and characterize the candidate orbits. For selected systems, we combine the astrometry with published RVs to estimate the component masses.

\section{Data and Methods}
\label{sec:data}

Cross-matching the 383 WR stars in the catalog of \citet{Rate+2020} with \textit{Gaia} DR4 yielded unique counterparts for 228 stars, each with valid along-scan (AL) astrometry from at least 30 transits. We used the AL measurements for both the period search and the orbital fits. Observation times are expressed in Barycentric Coordinate Time (TCB), with J2017.5 as the reference epoch.

We searched for periodic signals using the astrometric generalized Lomb--Scargle (AGLS) periodogram of \citet{Delisle+2022}. For the period search, the CCD measurements within each transit were averaged with weights proportional to the inverse square of their formal uncertainties. The search covered periods of 10--10\,000 days on a uniform frequency grid with a spacing of $\Delta f \leq 1/(8T)$, where $T$ is the observational baseline for each star.

The orbital fits used all valid individual AL CCD measurements and the Keplerian astrometric model adopted for Gaia~BH3 \footnote{\url{https://www.cosmos.esa.int/web/gaia/gaia-bhthree}} \citep{GaiaBH3+2024}. For each star, we used the periods of the AGLS peaks as initial guesses and retained the converged solution with the highest likelihood.

To compare the orbital and single-star models, we used the difference in the Bayesian information criterion (BIC), $\Delta \rm{BIC} = \rm{BIC}_{\rm{single}} - \rm{BIC}_{\rm{binary}}$. Larger values of $\Delta \rm{BIC}$ indicate stronger observational support for the binary orbital model. 19 stars satisfied both selection criteria, $\Delta \rm{BIC} \geq 10$ and $\chi_\nu^2 < 3$, where $\chi_\nu^2$ is the reduced chi-square of the orbital fit.

After inspecting the individual orbital solutions, we excluded 7 systems. Reasons for exclusion included a best-fit period at the upper search limit of 10\,000 days, a near-degeneracy between orbital motion and annual parallax for periods close to 1~yr, and a negative fitted parallax. The final sample comprises 12 candidate astrometric binaries.

\section{Results}
\label{sec:results}

\subsection{Photocentric Orbits and Period Comparisons}
\label{sec:wr-screening}
\begin{figure}[!htbp]
    \centering
    \includegraphics[width=0.54\linewidth]{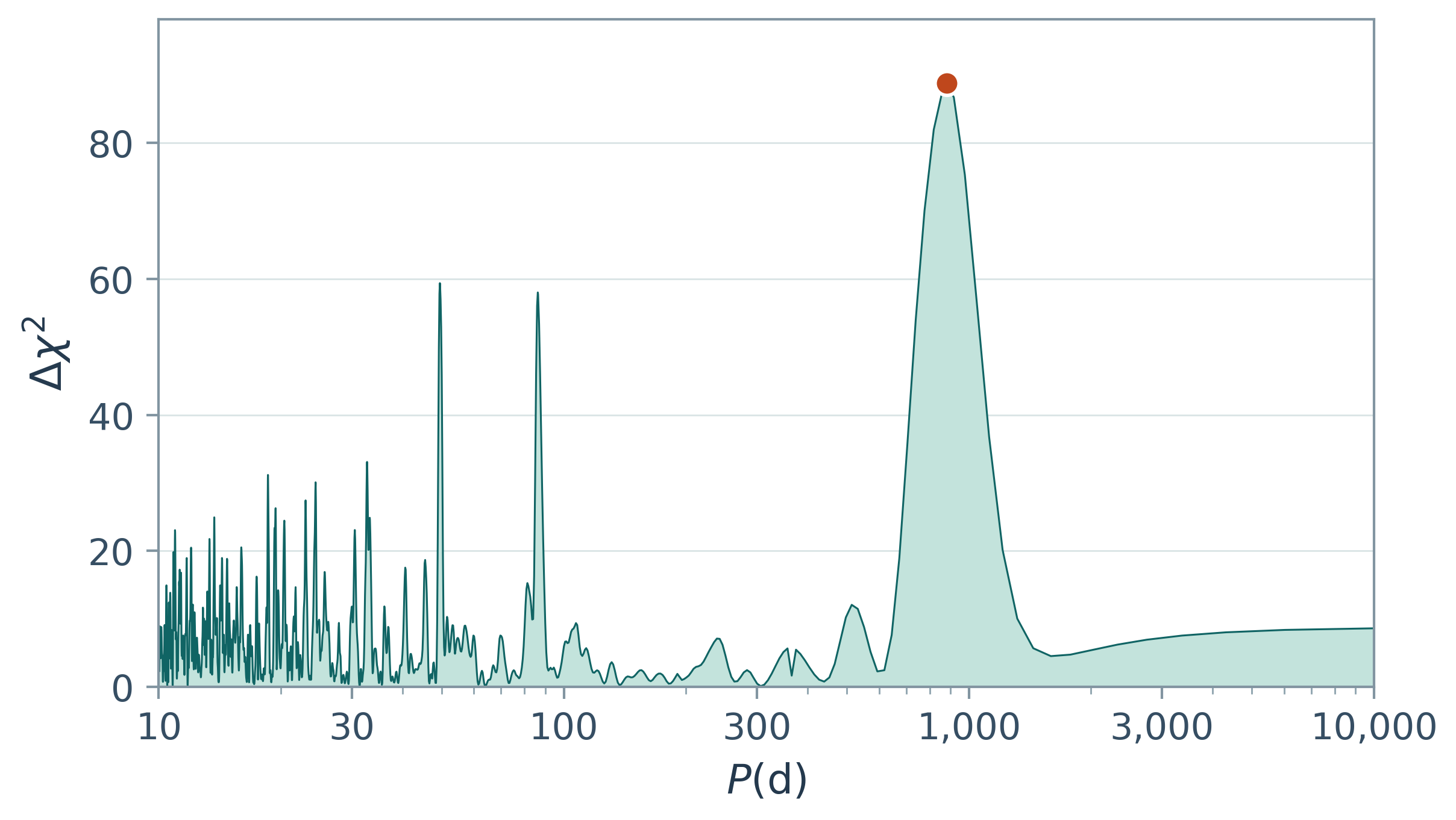}\hfill
    \includegraphics[width=0.439\linewidth]{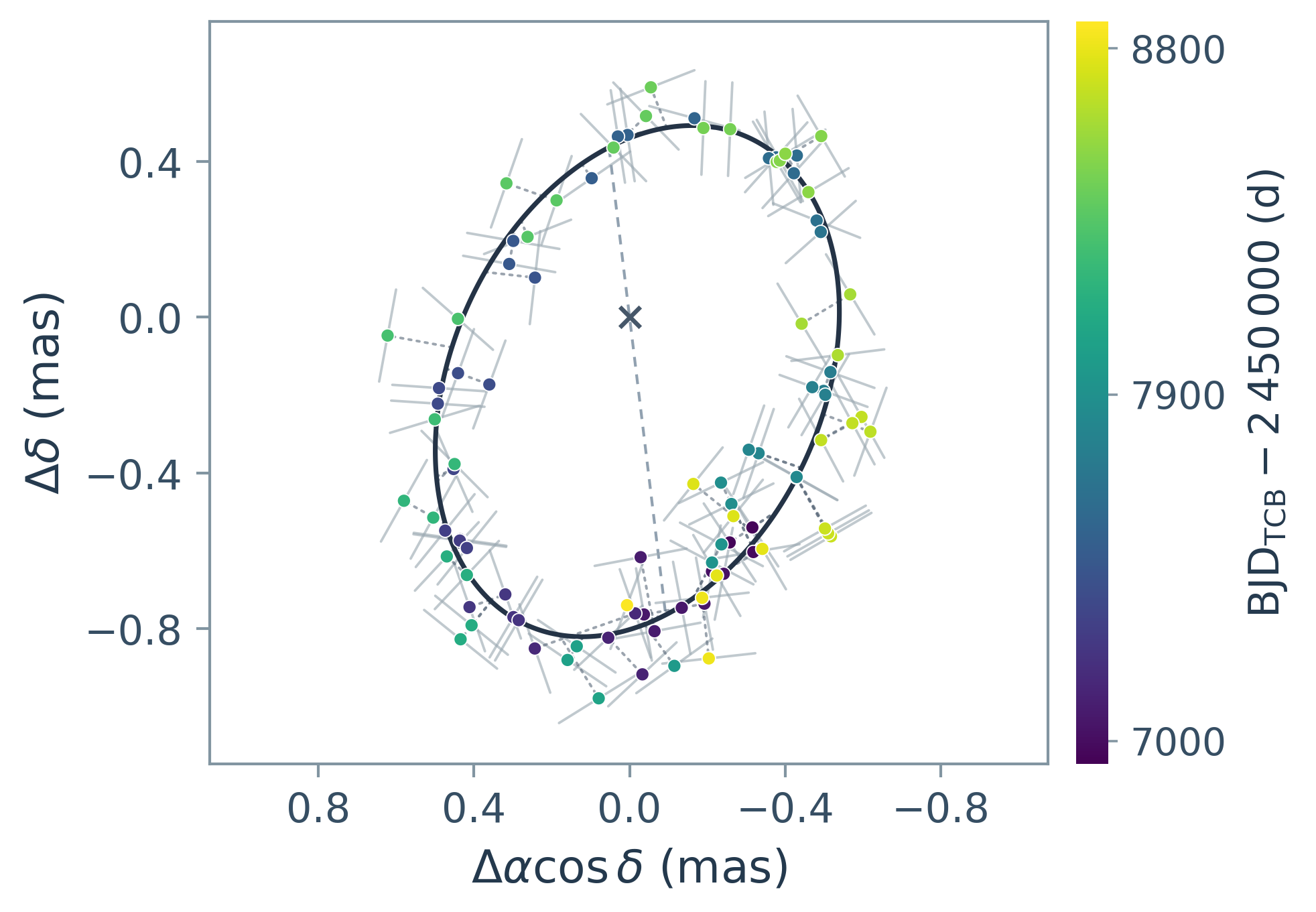}
    \caption{Period search and photocentric orbit of WR~143. The left panel shows the AGLS periodogram. The orange dot marks the peak used to initialize the best-fit orbital solution. The right panel shows the projected photocentric orbit. Each point gives the model position displaced by the AL residual in the scan direction. The color indicates the observation epoch. The cross marks the system barycenter, and the dashed line connects periastron and apastron.}
    \label{fig:ex_wr143}
\end{figure}

Figure~\ref{fig:ex_wr143} illustrates the period search and orbital fit for WR~143 (\textit{Gaia} DR4 source ID 2064136925704910080). The AGLS periodogram has a prominent peak at $P\simeq882.5$ days. With this initial period, the fit to all valid AL CCD measurements yields $P=889.87$ days and $e=0.273$. The right panel shows the projected orbit.

The 12 candidate astrometric binaries listed in Table~\ref{tab:wr12-fits}. Their best-fit orbital periods ranging from 30.83 to 2583.49 days, with a median of 721.47 days. The two WN stars, WR~115-1 and WR~105, have periods of 30.83 and 1211.52 days, respectively. WR~98, the only transitional WN/C star in the sample, has a period of 47.68 days. For the nine WC stars, the orbital periods range from 91.31 to 2583.49 days, with a median of 889.87 days. Only one WC star has a period shorter than 100 days, and four have periods longer than 1000 days.

\begin{deluxetable*}{llcrrrrrclc}[htbp]
\tabletypesize{\scriptsize}
\setlength{\tabcolsep}{1.94pt}
\tablecaption{Photocentric Orbits and Literature Classifications of the 12 Candidate WR Binaries\label{tab:wr12-fits}}
\tablehead{
  \colhead{Target} & \colhead{Gaia DR4 Source ID} & \colhead{Type} & \colhead{$P$} & \colhead{$e$} & \colhead{$i$} & \colhead{$a_0$} & \colhead{$\varpi$} & \colhead{NSS} & \colhead{Classification} & \colhead{Refs.} \\
  \colhead{} & \colhead{} & \colhead{} & \colhead{(d)} & \colhead{} & \colhead{($^\circ$)} & \colhead{(mas)} & \colhead{(mas)} & \colhead{} & \colhead{} & \colhead{}
}
\startdata
    WR~14 & 5328783280128054784 & WC & $91.311\pm0.249$ & $0.726\pm0.241$ & $74.9\pm6.3$ & $0.281\pm0.223$ & $0.481\pm0.018$ & $\cdots$ & SB1? & [1] \\
    WR~60-2 & 5866506721648610816 & WC & $182.84\pm0.70$ & $0.690\pm0.182$ & $94.2\pm12.9$ & $12.73\pm10.79$ & $1.56\pm1.04$ & $\cdots$ & $\cdots$ & $\cdots$ \\
    WR~69 & 5875086524484367232 & WC & $2212.94\pm373.61$\tablenotemark{b} & $0.314\pm0.112$ & $48.6\pm9.3$ & $0.849\pm0.200$ & $0.291\pm0.014$ & $\cdots$ & SB2 & [2] \\
    WR~70 & 5882096598319863936 & WC & $1002.01\pm32.50$ & $0.211\pm0.383$ & $77.6\pm6.7$ & $0.114\pm0.060$ & $0.274\pm0.013$ & \texttt{Orbital} & SB2, CWB & [3] \\
    WR~93 & 5976045567560658560 & WC & $2583.49\pm1224.88$\tablenotemark{b} & $0.299\pm0.313$ & $119.5\pm14.1$ & $0.996\pm3.596$ & $0.549\pm0.023$ & $\cdots$ & SB2?, VB & [1] \\
    WR~98 & 4053745100746865152 & WN/C & $47.682\pm0.223$ & $0.860\pm0.293$ & $52.0\pm43.3$ & $0.107\pm0.115$ & $0.362\pm0.029$ & $\cdots$ & SB2\tablenotemark{c} & [4] \\
    WR~98a & 4056719657597352832 & WC & $553.06\pm13.43$ & $0.950$\tablenotemark{a} & $78.1\pm35.3$ & $2.08\pm7.86$ & $0.427\pm0.107$ & $\cdots$ & CWB & [5] \\
    WR~105 & 4069167881581956864 & WN & $1211.52\pm32.09$ & $0.393\pm0.187$ & $135.3\pm9.2$ & $0.896\pm0.190$ & $0.273\pm0.086$ & $\cdots$ & $\cdots$ & $\cdots$ \\
    WR~115-1 & 4152476297066998784 & WN & $30.833\pm0.094$ & $0.368\pm0.310$ & $84.6\pm10.7$ & $0.192\pm0.178$ & $0.302\pm0.022$ & $\cdots$ & $\cdots$ & $\cdots$ \\
    WR~140 & 2081261372633822592 & WC & $2409.61\pm269.30$\tablenotemark{b} & $0.942\pm0.069$ & $123.7\pm7.3$ & $1.33\pm0.54$ & $0.543\pm0.011$ & $\cdots$ & SB2\tablenotemark{c}, VB, CWB & [6] \\
    WR~142a & 2068434332539101056 & WC & $124.37\pm0.64$ & $0.069\pm0.285$ & $133.9\pm15.6$ & $0.342\pm0.057$ & $0.514\pm0.048$ & $\cdots$ & $\cdots$ & $\cdots$ \\
    WR~143 & 2064136925704910080 & WC & $889.87\pm7.97$ & $0.273\pm0.059$ & $134.0\pm4.1$ & $0.701\pm0.029$ & $0.471\pm0.023$ & \texttt{Orbital} & d.e.l. & $\cdots$
\enddata
\tabletypesize{\footnotesize}
\tablenotetext{a}{The fit reached the imposed upper bound of $e=0.95$.}
\tablenotetext{b}{The fitted period exceeds the time span of the \textit{Gaia} observations.}
\tablenotetext{c}{Published RVs are available for both components of this SB2.}
\tablecomments{We derived the orbital parameters from \textit{Gaia} DR4 AL astrometry alone. The NSS column gives the \textit{Gaia} DR4 non-single-star solution type. The WR spectral types and binary classifications are from the Galactic WR Catalogue \footnote{\url{https://pacrowther.staff.shef.ac.uk/WRcat/}} \citep{Rosslowe+2015}, with updates from the references in the last column. SB1 and SB2 denote single- and double-lined spectroscopic binaries, respectively. VB denotes a visual binary, CWB a colliding-wind binary, and d.e.l. diluted emission lines. A question mark indicates an uncertain classification. Ellipses indicate unavailable entries.}
\tablerefs{[1]~\citet{Deshmukh+2024}, [2]~\citet{Williams+2000}, [3]~\citet{Williams+2013}, [4]~\citet{Gamen+2002}, [5]~\citet{Monnier+1999}, [6]~\citet{Thomas+2021}.}
\end{deluxetable*}

\begin{figure}[htbp]
    \centering
    \includegraphics[width=0.594\linewidth]{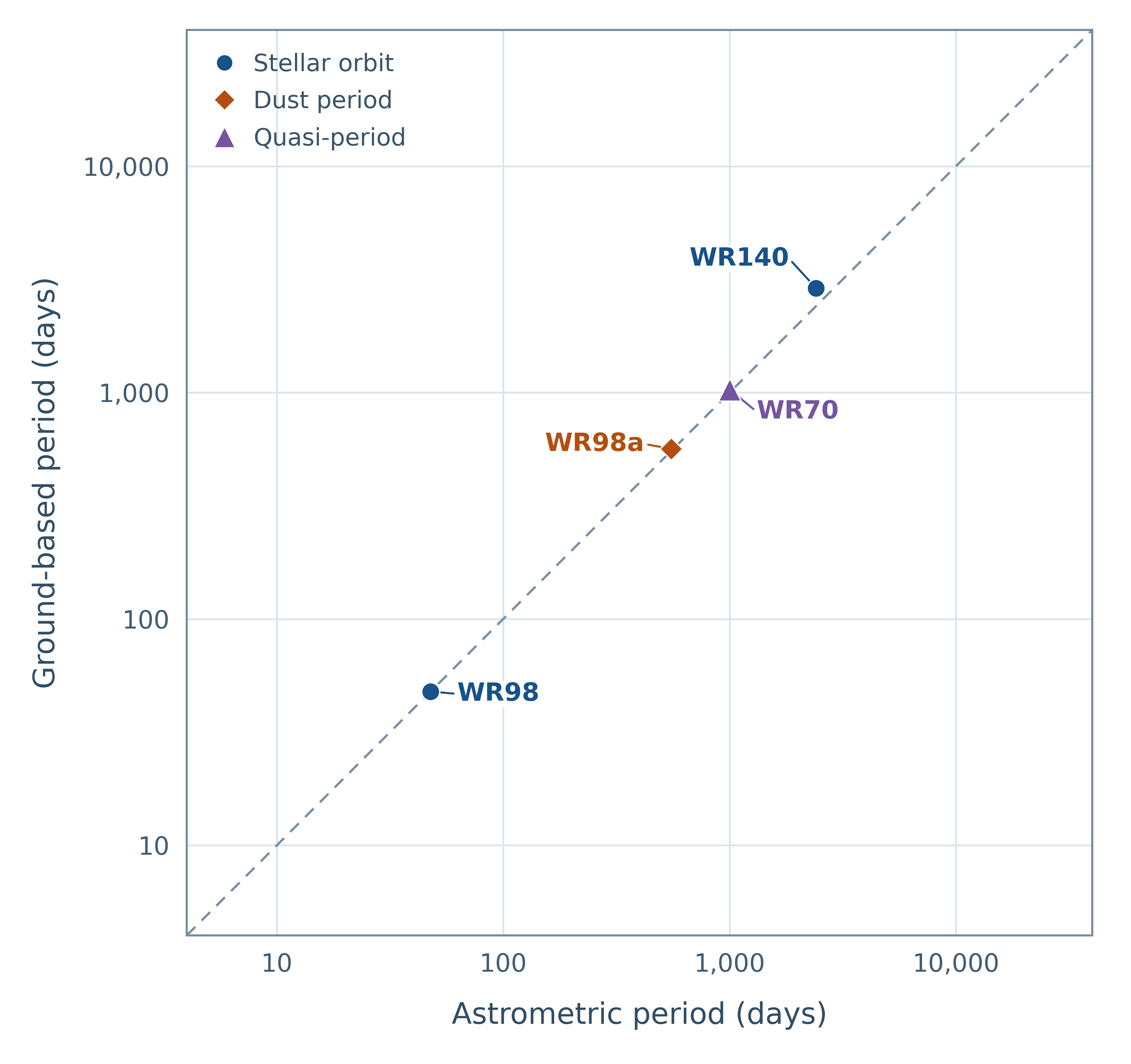}
    \caption{Astrometric periods from this work (horizontal axis) compared with published periods and variability timescales (vertical axis). Blue circles denote orbital periods. The orange diamond and purple triangle mark the timescales of periodic and quasi-periodic variations in infrared dust emission, respectively. The dashed line marks the one-to-one relation.}
    \label{fig:period}
\end{figure}

Figure~\ref{fig:period} compares the astrometric periods of four candidates with independent ground-based measurements of orbital periods. For WR~98, the astrometric period differs by only 0.3\% from the spectroscopic orbital period reported by \citet{Gamen+2002}. Near-infrared photometry of WR~98a yielded a period of $564 \pm 8$ days \citep{Williams+2003}. In WR~70, infrared emission from circumstellar dust varies quasi-periodically on a timescale of about 1030 days \citep{Williams+2013}. The astrometric periods of WR~98a and WR~70 differ from these infrared timescales by 1.9\% and 2.7\%, respectively. This agreement suggests that orbital motion may modulate circumstellar dust formation and the resulting infrared emission.

For WR~140, the astrometric period of $2409.61 \pm 269.30$ days agrees to within $2\sigma$ with the orbital period of $2895.00 \pm 0.29$ days derived by \citet{Thomas+2021} from interferometric and spectroscopic observations. The \textit{Gaia} observations span 1893 days, covering only 65.4\% of the published orbital period. This limited phase coverage may explain both the large uncertainty in the astrometric period and its offset from the published value.

\subsection{Joint Astrometric and Spectroscopic Orbits}

For SB2s with published RV measurements of both components, we jointly fit the \textit{Gaia} AL measurements and the published RVs to constrain the orbital parameters and component masses. Following \citet{Halbwachs+2014}, we express the projected masses of the two components as

\begin{equation}
\begin{aligned}
    M_{\rm WR}\sin^3 i &= \frac{P(1-e^2)^{3/2}}{2\pi G}(K_{\rm WR}+K_2)^2K_2,\\
    M_2\sin^3 i &= \frac{P(1-e^2)^{3/2}}{2\pi G}(K_{\rm WR}+K_2)^2K_{\rm WR},
\end{aligned}
\label{eq:sb2_mass}
\end{equation}
where $K_{\rm WR}$ and $K_2$ are the RV semiamplitudes of the WR star and its companion, respectively, and $G$ is the gravitational constant. The mass ratio is $M_{\rm WR}/M_2=K_2/K_{\rm WR}$. 

Under the assumption of a constant flux ratio between the two components, the photocentric and relative orbits share the same inclination $i$ \citep{Penoyre+2020,Arenou+2026doc}. \textit{Gaia} can thus constrain $i$ by tracing the motion of the photocenter. Combining this constraint with the projected masses from Equation~\eqref{eq:sb2_mass} allows us to determine the dynamical masses of both components.

\subsubsection{WR~98}

WR~98 (HDE~318016) is an SB2 consisting of a transitional WN/C star and a late O-type companion. \citet{Gamen+2002} found that the RVs of the nitrogen and carbon emission lines vary in phase with each other and in antiphase with those of the hydrogen absorption lines. Both sets of emission lines thus trace the motion of the same WR star, while the absorption lines trace its companion. The orbital period of $47.682 \pm 0.223$ days derived from \textit{Gaia} astrometry alone is only 0.30\% shorter than the spectroscopic period of $47.825 \pm 0.005$ days.

\begin{figure*}[htbp]
    \centering
    \includegraphics[width=\textwidth]{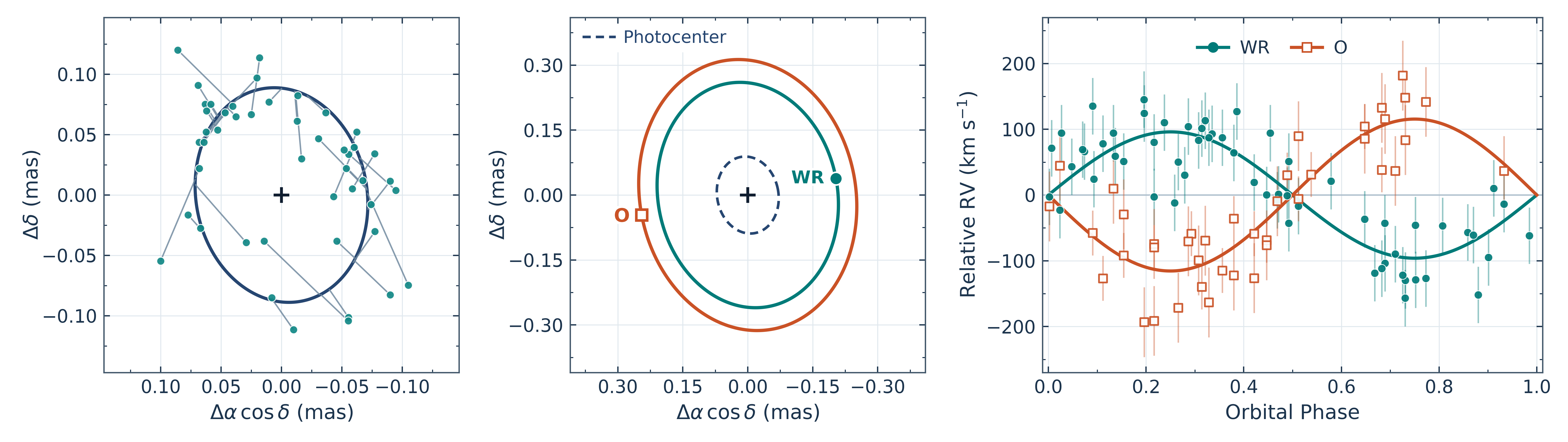}
    \caption{Joint fit to \textit{Gaia} astrometry and the RVs of both components of WR~98. The left panel shows the projected photocentric orbit, with gray line segments indicating the AL residuals. The middle panel shows the projected orbits of the WR and O stars about the barycenter (cross). The dashed blue curve traces the photocentric orbit. The right panel shows the relative RVs folded on the orbital period. Filled circles and open squares represent measurements of the WR and O stars, respectively \citep{Gamen+2002}. Solid curves show the best-fit model. Phase zero corresponds to conjunction with the WR star in front.}
    \label{fig:wr98_orbit_rv}
\end{figure*}

The joint fit for WR~98 included 101 RV measurements at 62 epochs from \citet{Gamen+2002}. The \ion{N}{5} emission line at 4604 $\mathring{\mathrm{A}}$ traces the motion of the WR star, while the H$\gamma$ and H$\beta$ absorption lines trace that of its companion. Since the joint fit yielded an eccentricity consistent with zero, we adopted a circular orbit. The resulting orbital period, $P = 47.8249^{+0.0064}_{-0.0069}$ days, agrees with the spectroscopic value. Figure~\ref{fig:wr98_orbit_rv} shows the best-fit photocentric orbit and RV curves.


The joint fit yields RV semiamplitudes of
$K_{\rm{WR}} = 96.1^{+8.2}_{-7.1}~\rm{km~s^{-1}}$ and $K_2 = 115.5^{+10.2}_{-9.4}~\rm{km~s^{-1}}$, corresponding to a mass ratio of $M_{\rm{WR}} / M_2 = 1.20^{+0.14}_{-0.13}$. Given the weak astrometric constraint on the orbital inclination, we report only the projected masses, $M_{\rm{WR}} \sin^3 i = 25.6^{+5.5}_{-4.5}~{\rm M_\odot}$ and $M_2 \sin^3 i = 21.3^{+4.4}_{-3.5}~{\rm M_\odot}$.

\subsubsection{WR~140}

\begin{figure*}[htbp]
    \centering
    \includegraphics[width=\textwidth]{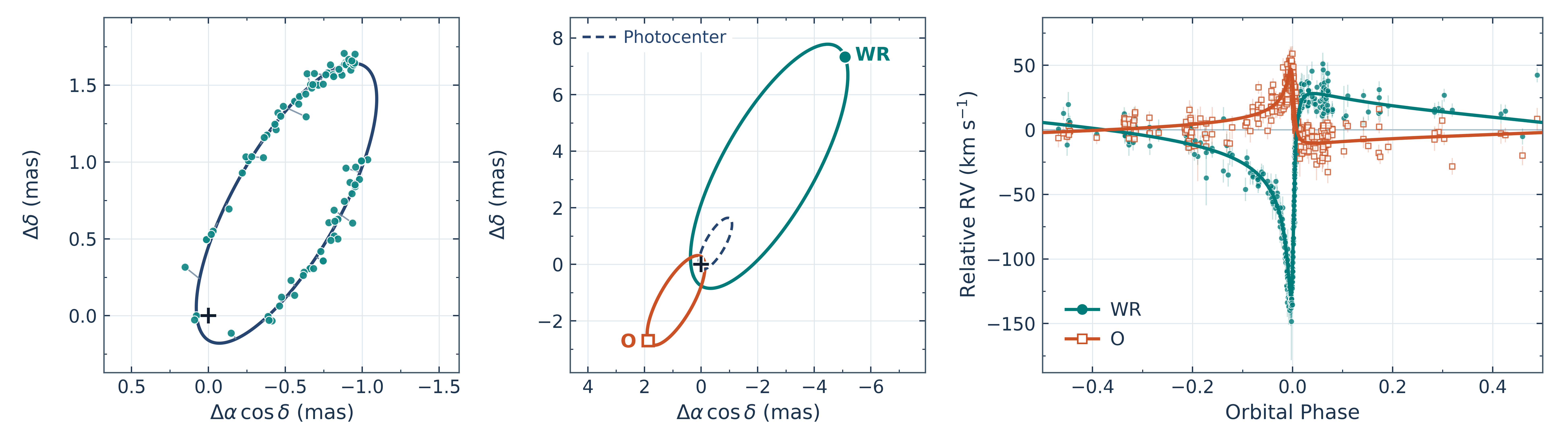}
    \caption{Joint astrometric and spectroscopic fit for WR~140. The panels and symbols are the same as in Figure~\ref{fig:wr98_orbit_rv}. The RV measurements are from \citet{Marchenko+2003}, \citet{Fahed+2011}, and \citet{Thomas+2021}. Phase zero corresponds to periastron passage.}
    \label{fig:wr140_orbit_rv}
\end{figure*}

WR~140 (HD~193793) is a colliding-wind binary consisting of a WC7pd star and an O5.5fc companion in a long-period, highly eccentric orbit. The RV data set comprises 925 measurements at 472 epochs, including 465 for the WR star and 460 for the O star \citep{Marchenko+2003,Fahed+2011,Thomas+2021}. The joint fit yields an orbital period of $P = 2895.30^{+0.42}_{-0.48}$ days and an eccentricity of $e = 0.8974^{+0.0047}_{-0.0045}$. Both values agree with those derived by \citet{Thomas+2021} from interferometry and double-lined spectroscopy. Figure~\ref{fig:wr140_orbit_rv} shows the best-fit photocentric orbit and RV curves. The photocentric orbit has an angular semimajor axis of $a_0 = 1.236^{+0.024}_{-0.023}~\rm{mas}$ and an inclination of $i = (121.92^{+1.84}_{-1.70})^\circ$.

The RV semiamplitudes are $K_{\rm{WR}} = 77.9^{+2.1}_{-1.7}~\rm{km~s^{-1}}$ and $K_2 = 28.6^{+1.7}_{-2.0}~\rm{km~s^{-1}}$, implying a mass ratio of $M_{\rm{WR}} / M_2 = 0.367^{+0.030}_{-0.031}$. Combining these semiamplitudes with the inclination from the joint fit yields dynamical masses of $13.71^{+1.81}_{-1.64}~{\rm M_\odot}$ for the WR star and $37.31^{+3.16}_{-2.67}~{\rm M_\odot}$ for the O star. 

Adopting the orbital distance, \citet{Thomas+2021} derived lower masses of $10.31 \pm 0.45~{\rm M_\odot}$ and $29.27 \pm 1.14~{\rm M_\odot}$, respectively. Although both analyses use the same RV data, differences in how they constrain the orbital inclination, treat RV zero points, and model RV uncertainties may contribute to the discrepancy in the inferred masses. Emission from the stellar winds and the wind collision region may also distort the line profiles and introduce systematic biases in the measured RVs \citep{Thomas+2021,Grant+2022}.

\subsection{Companion Masses from Photocentric Orbits}

Under the assumption that the companion contributes negligibly to the \textit{Gaia} $G$-band flux, the photocenter closely traces the orbit of the WR star about the system barycenter. In this limit, Kepler's third law yields the astrometric mass function
\begin{equation}
    f_{\mathrm{AL}} = M_\odot
    \frac{(a_0/\varpi)^3}{(P/\mathrm{yr})^2}
    \simeq \frac{M_2^3}{(M_1 + M_2)^2},
    \label{eq:fm}
\end{equation}
where $a_0$ is the fitted angular semimajor axis of the photocentric orbit, $\varpi$ is the parallax, and $P$ is the orbital period. The WR star and its companion have masses $M_1 \equiv M_{\mathrm{WR}}$ and $M_2$, respectively.

Excluding known and suspected SB2s leaves seven candidates. Published WR mass estimates are available for three of these systems, WR~14, WR~105, and WR~142a, and are based primarily on stellar atmosphere models and mass--luminosity relations \citep{Sander+2019,Hamann+2019,Pasquali+2002}. For WR~105 and WR~142a, we considered two mass estimates per star. Each adopted WR mass was combined with the astrometric mass function to infer the companion mass under the assumption of negligible companion flux (Table~\ref{tab:wr7-companion-masses}). We propagated the uncertainties in $P$, $a_0$, and $\varpi$ using their covariance matrix and included the published uncertainty in $M_{\rm{WR}}$ for WR~14. For WR~105 and WR~142a, we held $M_{\rm{WR}}$ fixed at each adopted value because individual mass uncertainties were unavailable.

WR~14 and WR~105 have similar astrometric mass functions of approximately $3.2~{\rm M_\odot}$. Assuming negligible companion flux in the \textit{Gaia} $G$ band, we infer a companion mass of $16.90^{+6.49}_{-6.47}~{\rm M_\odot}$ for WR~14. For WR~105, the adopted WR masses of $25$ and $27~{\rm M_\odot}$ yield companion masses of $18.15 \pm 6.03~{\rm M_\odot}$ and $18.92 \pm 6.24~{\rm M_\odot}$, respectively. The corresponding estimates for WR~142a are $9.00 \pm 2.61~{\rm M_\odot}$ and $9.95 \pm 2.81~{\rm M_\odot}$ for adopted WR masses of $7.9$ and $9.7~{\rm M_\odot}$, respectively.

Increasing $M_{\rm{WR}}$ by 8\% for WR~105 and 23\% for WR~142a raises the inferred $M_2$ by only 4\% and 11\%, respectively. Both changes are well within the statistical uncertainties, indicating that the inferred companion masses are relatively insensitive to the adopted WR masses over the ranges considered. For each system, we report the mean and standard deviation of an equally weighted mixture of the two companion mass distributions. This yields $M_2 = 18.54 \pm 6.15~{\rm M_\odot}$ for WR~105 and $M_2 = 9.48 \pm 2.75~{\rm M_\odot}$ for WR~142a. In both cases, uncertainties in the astrometric orbital parameters and parallaxes dominate the error budget.

If the companion contributes appreciably to the optical flux, the photocenter no longer traces the orbit of the WR star about the barycenter. The astrometric mass function alone is then insufficient to determine the true mass or nature of the companion, so spectroscopic observations and independent constraints on the flux ratio are also needed.

\begin{deluxetable*}{llrrrrrlc}[!htbp]
\tabletypesize{\footnotesize}
\tablecaption{Astrometric Mass Functions and Companion Masses Assuming Negligible Companion Light\label{tab:wr7-companion-masses}}
\tablehead{
    \colhead{Target} & \colhead{Subtype} & \colhead{$P$} & \colhead{$f_{\rm AL}$} & \colhead{$\sigma_f$} & \colhead{$M_{\rm WR}$} & \colhead{$M_{2,\rm dark}$} & \colhead{Basis for $M_{\rm WR}$} & \colhead{Ref.} \\
    \colhead{} & \colhead{} & \colhead{(d)} & \colhead{($\rm M_\odot$)} & \colhead{($\rm M_\odot$)} & \colhead{($\rm M_\odot$)} & \colhead{($\rm M_\odot$)} & \colhead{} & \colhead{}
}
\startdata
    WR~14 & WC7 & $91.31\pm0.25$ & $3.17$ & $2.57$ & $22.1^{+2.3}_{-1.9}$ & $16.90^{+6.49}_{-6.47}$ & Atmosphere model and WC M--L relation & [1] \\
    WR~105 & WN9h & $1211.52\pm32.09$ & $3.21$ & $2.30$ & $25$\tablenotemark{a} & $18.15\pm6.03$ & WNL evolutionary M--L relation & [2] \\
     &  &  &  &  & $27$\tablenotemark{a} & $18.92\pm6.24$ & Homogeneous He-star M--L relation & {} \\
    WR~142a & WC8 & $124.37\pm0.64$ & $2.55$ & $1.43$ & $7.9$\tablenotemark{a} & $9.00\pm2.61$ & M--L relation, mean WC8 luminosity & [3] \\
     &  &  &  &  & $9.7$\tablenotemark{a} & $9.95\pm2.81$ & M--L relation, WR~135 luminosity & {}
\enddata
\tablenotetext{a}{The reference gives no individual uncertainty for the WR mass. We held this mass fixed when propagating the uncertainties.}
\tablecomments{We infer $M_{2,\rm dark}$ by assuming that the companion contributes negligibly to the \textit{Gaia} $G$-band flux. The quantity $\sigma_f$ is the uncertainty in $f_{\rm AL}$. M--L denotes a mass--luminosity relation, and WNL denotes a late-type WN star.}
\tablerefs{[1]~\citet{Sander+2019}, [2]~\citet{Hamann+2019}, and [3]~\citet{Pasquali+2002}.}
\end{deluxetable*}

\section{Summary}
\label{sec:summary}

Using \textit{Gaia} DR4 epoch astrometry, we searched 228 Galactic WR stars for photocentric orbits with periods of 10--10\,000 days. The search yielded 12 candidates with best-fit periods ranging from 30.83 to 2583.49 days and a median of 721.47 days. The sample comprises two WN stars, nine WC stars, and one transitional WN/C star. Four of the nine WC stars have periods longer than 1000 days. For WR~98a and WR~70, the astrometric periods agree with their respective infrared variability timescales to within 3\%. This agreement is consistent with orbital modulation of circumstellar dust formation and the resulting infrared emission.

Five of the 12 candidates are known or suspected SB2s. For WR~98 and WR~140, we jointly fit the \textit{Gaia} astrometry and published RVs of both components. The joint fit for WR~140 yields an orbital period of $P = 2895.30^{+0.42}_{-0.48}$ days and an inclination of $i = (121.92^{+1.84}_{-1.70})^\circ$. The corresponding dynamical masses are $13.71^{+1.81}_{-1.64}~{\rm M_\odot}$ for the WR star and $37.31^{+3.16}_{-2.67}~{\rm M_\odot}$ for the O star. For WR~98, the astrometric and spectroscopic periods agree to within 0.3\%, but the inclination remains too poorly constrained to determine reliable dynamical masses. A joint fit assuming a circular orbit yields the projected masses $M_{\rm WR} \sin^{3}i = 25.6^{+5.5}_{-4.5}~{\rm M_\odot}$ and $M_{\rm 2} \sin^{3}i = 21.3^{+4.4}_{-3.5}~{\rm M_\odot}$.

Of the seven remaining candidates, three have published WR mass estimates. Assuming negligible companion flux in the \textit{Gaia} $G$ band, we infer companion masses of $16.90^{+6.49}_{-6.47}~{\rm M_\odot}$ for WR~14, $18.54 \pm 6.15~{\rm M_\odot}$ for WR~105, and $9.48 \pm 2.75~{\rm M_\odot}$ for WR~142a.

Our results demonstrate that \textit{Gaia} epoch astrometry complements spectroscopy and interferometry in identifying unresolved WR binaries. Combining these data with RVs of both components could expand the sample of WR binaries with measured dynamical masses and provide new observational constraints on models of massive binary evolution.

\begin{acknowledgments}
This work was supported by the National Natural Science Foundation of China (grants 12503071, 12403077, and 12403041), the National Key R\&D Program of China (grant 2024YFA1611504), and the Xinjiang Talent Development Fund (grant XJRC-2025-KJ-YJ-CXPT-180).

This work has made use of data from the European Space Agency (ESA) mission {\it Gaia} (\url{https://www.cosmos.esa.int/gaia}), processed by the {\it Gaia} Data Processing and Analysis Consortium (DPAC, \url{https://www.cosmos.esa.int/web/gaia/dpac/consortium}). Funding for the DPAC has been provided by national institutions, in particular the institutions participating in the {\it Gaia} Multilateral Agreement.
\end{acknowledgments}

\bibliography{reference}{}
\bibliographystyle{aasjournalv7}



\end{document}